\documentclass[11pt,a4paper]{article}

\usepackage[margin=2.5cm]{geometry}
\usepackage{amsmath,amssymb}
\usepackage{graphicx}
\usepackage[hidelinks]{hyperref}

\title{\textbf{Chien-Shiung Wu: From Quantum Entanglement to Parity Nonconservation}\footnote{\small English translation of the Chinese article  in \emph{Emerging Science and Technology}, 
  {\bf 3} (3),  225 (2024), which includes the  WeChat articles  
Yu Shi, ``Young Chien-Shiung Wu: China, Berkeley, and the Atomic Bomb Program,''  \emph{Micius Salon}, August 12, 2024, as Sec.~1.1-3; and  Yu Shi, ``How Was Parity Nonconservation Discovered?,'' \emph{The Intellectual}, August 13, 2024.  as Sec.~3. It significantly extends a previous  paper Yu Shi, Scientific Spirit of Chien-Shiung Wu: From Quantum Entanglement to Parity Nonconservation, Int. J. Mod. Phys. A {\bf  40}, 2546001 (2025). }}

\author{Yu Shi$^{1,2}$\\
  {\small $^{1}$   Wilczek Quantum Center, Shanghai Institute for Advanced Studies USTC, Shanghai 201315, China}\\
  {\small $^{2}$ University of Science and Technology of China, Hefei 230026, China} }
\date{ }

\begin{document}
\maketitle

\begin{abstract}
\noindent
This paper is based on the author's speech at the International Symposium
Commemorating the 110th Birth Anniversary of Chien-Shiung Wu on 31  May 2022.
We give an overview of the scientific work of Chien-Shiung Wu, with
emphasis on her two contributions indicated in the title: quantum
entanglement and parity nonconservation. Her PhD work on radioactive xenon
later became important in the Manhattan Project, while her wartime works
on slow neutron effects and radioactive detectors were published during
the period from 1946 to 1948. Before the parity revolution, Wu had already
become a top expert on $\beta$ decay, having published more than 50 papers
on this subject between 1946 and 1956, the most important of which is her
1949 test of Fermi's theory of $\beta$ decay with Albert. In 1950, she and
Shaknov tested the predictions of quantum electrodynamics using
electron--positron annihilation, realizing a quantum entangled state of
the polarizations of spatially separated photons and measuring the
correlation. We also review the process of the discovery of parity
nonconservation in weak interactions. The great theoretical breakthrough
of Lee and Yang initiated the parity revolution, but they did not give a
definite conclusion on whether parity is conserved; the experiment led by
Wu discovered for the first time that parity is indeed not conserved in
weak interactions. After Garwin, Lederman and Weinrich obtained a clear
positive result following the preliminary result of the Wu experiment, Wu
and her collaborators continued checking their experiment until the result
was completely certain. This, and her decision to undertake the experiment
in the first place, both show that what Wu pursued first of all was the
truth of the laws of physics and the reliability of the experiment.
Finally, we summarize her characteristics as a great experimental
physicist.

\end{abstract}

On the occasion of the 110th anniversary of the birth of Chien-Shiung Wu
(May 31, 1912 -- February 16, 1997), I surveyed all of Wu's scientific
work, systematically sorted out her scientific contributions, and
summarized her scientific spirit. The article first gives a comprehensive
overview of her entire academic career, and then focuses on the two
contributions indicated in the title---quantum entanglement and parity
nonconservation. The former is little known; the latter is well known,
but its details are still worth examining. There are also some new
findings, for example concerning her work in the Manhattan Project. This
article is based on my speech at the ``International Symposium Commemorating
the 110th Birth Anniversary of Chien-Shiung Wu'' (Southeast University,
May 31, 2022) and on the same speech at Shanxi University (June 10, 2022).
It expands the speech manuscript ``Chien-Shiung Wu's scientific
contributions and scientific spirit: from quantum entanglement to parity
nonconservation'' (Micius Salon WeChat, June 2, 2023).

\section{Overview of Chien-Shiung Wu's life and research work}

First, a comprehensive tour of the research work of Chien-Shiung Wu's
entire academic career.

\subsection{Setting out from China}

Travelling northwest from Shanghai along the expressway into Jiangsu
province, one soon passes a road sign reading ``Liuhe.'' I notice it every
time I pass, because Liuhe town is the hometown of Chien-Shiung Wu. The
town also has a port on the Yangtze River, which was the starting point
of He Zheng's voyages to the Western Ocean. Of course, He Zheng's going
out to the world had no direct connection with Wu's going out to the
world, but it left a deep impression on the young Wu. 

Wu was born on May
31, 1912. Her father, Zhongyi Wu, graduated from Nanyang Public School
(Nanyang Gongxue) and had participated in the Patriotic Study Society
(Aiguo Xueshe), the Tongmenghui (Chinese United League), and the Shanghai
Merchant Volunteer Corps. After returning to his hometown he founded the
Mingde School. Wu received from her father the edification of various
kinds of knowledge and progressive ideas, including knowledge of nature
and the notion of equality between men and women. At the age of 11, she
completed her studies at the Mingde School and went to the Second Girls'
Normal School of Suzhou; six years later she was recommended for admission
to National Central University (renamed National Nanjing University in
1949). Because of the regulations for graduates of normal schools, Wu
first studied for one year at China College (Zhongguo Gongxue) in
Shanghai, and thus became a student of Shih Hu. She once said that, apart
from her father, Shih Hu influenced her the most~\cite{ref1}.

In 1930, Wu came to Nanjing and entered National Central University. In
1933, Shih-Yuan Sze, four years older than Wu, obtained a doctorate of
science in France and took up the post of professor and chairman of the
Department of Physics at National Central University. At the University of
Paris, Shih-Yuan Sze carried out nuclear spectroscopy research under the
guidance of Marie Curie~\cite{ref2}. 

Radioactive atomic nuclei emit three
kinds of rays: $\alpha$ rays (helium nuclei), $\beta$ rays (electrons),
and $\gamma$ rays (photons). Nuclear spectroscopy measures the properties
of these rays, in particular their energy distributions, so as to infer
the properties of atomic nuclei. Shih-Yuan Sze did work in two aspects. The
first was the magnetic spectra of $\beta$ rays, that is, measuring the
momentum and energy of $\beta$ rays through their motion in a magnetic
field. Shi studied the $\beta$-ray magnetic spectra of thorium
C+C$'$+C$''$ and actinium C+C$'$+C$''$. Neither Shi nor others ever
explained what thorium C+C$'$+C$''$ and actinium C+C$'$+C$''$ mean. They
are mixtures of three radioactive elements each, using the code names of
that time, which have long fallen out of use. I have found that thorium C
is bismuth-212, thorium C$'$ is polonium-214, thorium C$''$ is
thallium-208, and actinium C is bismuth-211. Shi's other line of work was
the nuclear spectroscopic determination of the actinium series. After an
atomic nucleus emits an $\alpha$ ray, it can be in the ground state of
lowest energy, or in an excited state of slightly higher energy. This is
called the fine structure of $\alpha$ rays. A nucleus in an excited state
can emit a $\gamma$ ray and transition to the ground state. Shi found in
the actinium series that the energy difference between two such states
equals the energy of the $\gamma$ ray~\cite{ref2}. This proved the
existence of nuclear energy levels: when a nucleus transitions from a
higher level to a lower one, the energy difference is converted into the
energy of the $\gamma$ ray. 

At National Central University, Wu took
Shih-Yuan Sze's course on modern physics~\cite{ref1,ref3,ref4} and, under
his guidance, completed her undergraduate thesis, entitled ``Verification
of Bragg's diffraction equation for X-rays in
crystals''~\cite{ref4,ref5}. At that time Shi was engaged in X-ray
experiments on crystals and published a paper in 1936~\cite{ref6}. This
field developed into a long-term strength of Nanjing University.

In 1934, Wu graduated from National Central University. She first worked
for one year as a teaching assistant at Zhejiang University (it is said
that she was once a teaching assistant of Hsin P.~Soh (Xingbei Shu)), and then, on the
recommendation of the department chairman Shao-chung Chang (Shaozhong Zhang; an alumnus of
National Central University~\cite{ref7}), she came to the Institute of
Physics of Academia Sinica in Shanghai (the site is now the Shanghai
Institute of Microsystem and Information Technology of the Chinese Academy
of Sciences; the Zhaofeng Park opposite it is today's Zhongshan Park),
where she did one year of research (1935--1936) on gas spectra under the
guidance of Zing-whai Ku (Jinghui Gu)~\cite{ref2}. Zing-whai Ku was China's first woman
doctor of physics; her doctoral dissertation was spectroscopic work at the
University of Michigan under David M.~Dennison, an expert on molecular
structure. 

Gas spectra are based on the light emitted by the energy
changes of molecules. Nuclear spectroscopy, which Shi studied in Paris,
and X-ray crystal diffraction, which he studied at National Central
University, are likewise spectroscopies, while Wu's main field for many
years afterwards was $\beta$-ray spectra. It can be seen that the fields
Wu first touched in China were X-ray crystal diffraction and gas spectra.
Although these were not the radioactivity or nuclear physics she later
pursued, they had much in common with them. Moreover, she may also have
known something of Shih-Yuan Sze's earlier nuclear spectroscopy work. So
Wu's initial physics training in China was consistent with her later
$\beta$-ray and nuclear physics research.

In 1936, on the recommendation and advice of Zing-whai Ku, Wu went to the
United States at her own expense to study, her destination being the
University of Michigan. The financial support came from her uncle Wu
Zhuozhi~\cite{ref1}, who was the founder of the Jiangnan Automobile
Company of Nanjing (the predecessor of the Nanjing Public Transport
Company)~\cite{ref8}. Wu arrived in San Francisco, USA, in August 1936
and, after a short stay, went on to the University of Michigan. On the way
she visited the Department of Physics of the University of California,
Berkeley, in particular the Radiation Laboratory built by Ernest
O.~Lawrence (the predecessor of today's Lawrence Berkeley National
Laboratory), which housed Lawrence's cyclotron. She was deeply
impressed~\cite{ref1}. Lawrence had invented the cyclotron in the early
1930s and kept building enlarged versions of it. The first one was only
4~inches; what Wu saw in 1936 should have been the 27-inch machine; it
reached 37~inches in 1937 and 60~inches in 1939. In 1939 Lawrence won the
Nobel Prize in Physics for the cyclotron. During her stay at Berkeley, Wu
also learned that the University of Michigan practiced gender
discrimination, which contradicted the egalitarian ideas she had formed
since childhood; moreover, there were many Chinese students at Michigan at
the time, and she did not want to cluster with Chinese schoolmates after
coming to America. For these two reasons, Wu wished to stay and study at
Berkeley. She realized this wish successfully and became a PhD student in
the physics department. Luke Chia-Liu Yuan (grandson of Shikai Yuan), who
had accompanied her on the laboratory visit, later became her husband.

\subsection{Berkeley}

\subsubsection{Research work as a PhD student and postdoc}

Wu stayed at Berkeley for six years---four years as a PhD student
(1936--1940) and two years as a postdoc (1940--1942)---and her research
was continuous. After finishing the coursework of the first two years and
choosing a thesis advisor, Wu had hoped to follow the famous theorist
J.~Robert Oppenheimer, but she was not chosen; Lawrence accepted her and
became her advisor~\cite{ref1}. Wu would henceforth follow the road of
experimental physics.

In 1938, under Lawrence's guidance, she began her first research work at
Berkeley, on $\beta$ decay. Under the dominion of the weak interaction, a
neutron in the atomic nucleus transforms into a proton, emitting an
electron and an antineutrino; this is $\beta$ decay, and the electron here
is called the $\beta$ ray. Wu studied the X-rays excited by the $\beta$
rays emitted by radioactive lead. Interestingly, this part of her doctoral
work connected her earlier undergraduate thesis work with the main field
of her career---$\beta$ decay, including the parity nonconservation
experiment. This work was published in 1941; at the end of the paper she
thanked Lawrence for choosing the topic and for his guidance~\cite{ref9}.
It was the first paper published in Wu's career. That is to say, at the
very beginning of her career she had entered her later main field---$\beta$
decay. 

Wu's another mentor was Emilio Segr\`e. She did research with Segr\`e
for several years, obtained her doctorate in 1940, and then stayed on to
do two more years of postdoctoral work with him. Segr\`e had been Fermi's
student in the Italian period and came to the United States from Italy in
1938. Wu was Segr\`e's first student in America. Wu's nominal doctoral
advisor was Lawrence, but Segr\`e was also her mentor. In 1959, Segr\`e
shared the Nobel Prize in Physics for the discovery of the antiproton.

From 1939 to 1940, as another part of her dissertation work, Wu followed
Segr\`e in using neutrons produced by the 37-inch cyclotron to study
uranium fission products, in particular radioactive xenon. 

Earlier,
Segr\`e's postdoc A.~Lansdorf Jr.\ had discovered a radioactive element
which others identified as a radioactive isotope of xenon. Wu and Segr\`e
discovered another radioactive isotope of xenon~\cite{ref10}. Wu then
confirmed that these two radioactive isotopes were xenon-133 and
xenon-135 respectively~\cite{ref11}. However, because of secrecy, some of
the data were not published at the time, with the intention of publishing
them after the war. 

As described below, in 1944 Wu's earlier Berkeley
research results on xenon-135 made an important contribution to the
Manhattan Project, which developed the atomic bomb. In March 1945, Wu and
Segr\`e also published a paper, based on their earlier Berkeley work,
systematically describing these two radioactive isotopes of
xenon~\cite{ref12}. The two lines of work, guided by Lawrence and by
Segr\`e respectively, together constituted Wu's doctoral dissertation.
During her postdoctoral period (1940--1942), Wu collaborated with
G.~Friedlander, a graduate student of Glenn Seaborg, using cyclotron
neutrons to study radioactive mercury~\cite{ref13,ref14}.

\subsubsection{Friendships}

At Berkeley, besides Lawrence, Segr\`e and Oppenheimer, the professors Wu
knew well included Luis Walter Alvarez, who won the Nobel Prize in Physics
in 1968 for discovering resonance states, and Glenn Seaborg, who shared
the Nobel Prize in Chemistry in 1951 for the discovery of plutonium and
other transuranic elements. Among the classmates she knew well were Willis
Lamb, who later became her colleague at Columbia University and won the
Nobel Prize in Physics in 1955 for the Lamb shift of the hydrogen spectrum;
George Volkoff, who in 1939 studied with his advisor Oppenheimer the
formation of black holes by the gravitational collapse of stars; Robert
R.~Wilson, another student of Lawrence who later became the first director
of Fermi National Accelerator Laboratory; and so on.

Tsai-Chien Chiang's biography \emph{Chien-Shiung Wu} mentions~\cite{ref1}
that Volkoff provided a photograph of himself with Wu and
another classmate, in which Wu and that classmate were holding hands; it
says the classmate was Stanley Frankel, and Wu told Chiang that Frankel
was very smart but unfortunately made no outstanding
contribution~\cite{ref1}. In fact, Frankel \emph{did} make outstanding
contributions; they are just little known. Frankel was Oppenheimer's
postdoc and participated in the Manhattan Project, making important
contributions to the computations for the atomic and hydrogen bombs. He
was the first to introduce computers (IBM machines) into Los Alamos
Laboratory for scientific computing, and later used ENIAC, the first
general-purpose electronic computer. In 1949, because his father was a
Communist, he was forced to leave Los Alamos Laboratory and classified
work; he made important contributions to Monte Carlo computing and to the
development of personal computers~\cite{ref15,ref16}.

But Chiang recently made a correction: in 1996, Yang Chen-Ning and his
classmate Marvin L.~Goldberger helped identify the person in the
photograph as Robert Christy. 

Christy was a student of Oppenheimer who
made important contributions to the Manhattan Project, especially in the
detonation of the plutonium bomb. After ``father of the hydrogen bomb''
Teller testified at the Oppenheimer hearing, one day he met Christy and
extended his hand for a handshake, but Christy refused. Christy later also
served as provost of the California Institute of Technology, where he was
a colleague of Goldberger (Goldberger had been president of Caltech). The
biography written for him by his second wife records~\cite{ref17} that
Christy said Wu won the Nobel Prize for parity nonconservation---which was
of course a mistake. The book also records that Christy was deeply
impressed by Wu's multifaceted personality, and that his memories of Wu
even led him to have his two daughters learn Chinese. These circumstances
indicate that he was indeed especially impressed by Wu. Strangely, Volkoff
misidentified the person in the photo, because he and Christy knew each
other too well: both were undergraduates at the University of British
Columbia in Canada, the former one year senior to the latter, and Christy
also followed in Volkoff's footsteps, going to Berkeley to become a student
of Oppenheimer. Interestingly, quite a number of people mistakenly believe
that Wu won the Nobel Prize.

At Berkeley, Wu also became good friends with the biochemist Gwei-djen Lu,
who was visiting Berkeley from Cambridge, England. Later, from 1942 to
1945, Gwei-djen Lu worked at Columbia University, where she and Wu were
reunited~\cite{ref1}. She was an important factor in her mentor Joseph
Needham's turn to the history of Chinese science and technology. In 1957
she returned to Cambridge and herself turned to the history of Chinese
science and technology. Chiang's \emph{Chien-Shiung Wu} includes a
photograph showing Wu, Segr\`e, Oppenheimer, and an American
female classmate, but it fails to recognize that the other Chinese lady is
Gwei-djen Lu.

\subsubsection{A historical document}

On April 25, 1941, the \emph{Oakland Tribune} of Oakland, California,
carried a report about Wu~\cite{ref1,ref18,ref19}. I found this
report~\cite{ref19}. Wu was then working as a postdoc. It can also be seen
that the public already knew at that time that atomic nuclei could provide
enormous energy. The report offers a glimpse of Wu's situation then. It reads as follows
(original text; the indentation and line breaks of the newspaper are not
reproduced).

\begin{quote}\small
\noindent\textbf{PETITE CHINESE GIRL SHOWS RESEARCH IN ATOM SMASHING}\\
\textbf{Blackboard Treatise Backwards But Result Satisfies Scientists}

\medskip
\noindent BERKELEY, April 25. In a laboratory where science is smashing
atoms, a petite Chinese girl works on even terms with some of America's
top-notch physicists. This young woman is C.~S.~Wu, newcomer to the
University of California's physics research staff. Miss Wu, or more
properly, Dr.~Chien-Shiung Wu, looks as though she might be an actress or
an artist or a daughter of wealth in search of Occidental culture. To
strangers she appears shy and reticent. But before an audience of
physicists and advanced students she is confident, incisive. The other day
she was reviewing before such an audience some recent advances in nuclear
fission research. Nuclear fission is the phenomenon in which the nuclei of
certain atoms split roughly in half with terrific force, and is at present
the No.~1 hope as a source of atomic power. To make a certain point she
wrote a formula on the blackboard, but from right to left, which to an
Occidental is backwards. It turned out fine. Born in Shanghai in 1914,
Dr.~Wu won her master's degree in Chinese schools before she was 21
(translator's note: as in the original; it should have been a bachelor's
degree), then came to the United States to finish her academic education.
But her heart is in China. There is an almost militant air about her when
she speaks of ``China and democracy.'' She is preparing to return to her
homeland with the hope of rendering some service to China.
\end{quote}

\subsection{Wartime work}

\subsubsection{Smith College and Princeton}

In 1942, Wu finished her postdoctoral work. Despite being reported by the
\emph{Oakland Tribune} (see the last chapter of this article), Wu could
not stay at Berkeley, nor did she find a research position anywhere else.
Luke Chia-Liu Yuan found a job at the Radio Corporation of America (RCA)
in Princeton. Wu went to teach at Smith College in Northampton,
Massachusetts. This was a women's college, where Nancy Reagan (then Nancy
Davis) was then studying drama. Wu went to this school because Professor
Gladys Anslow of Smith College had come to Berkeley to do visiting
research, became friends with Wu, and invited Wu to work at Smith College
in the future~\cite{ref1,ref15}. Anslow was then using the Berkeley
cyclotron to study protein molecules and was called the first woman
scientist to work on that accelerator~\cite{ref18}. Anslow later served as
the master's thesis advisor of Xide Xie~\cite{ref1}. 

Smith College and Wu
were very friendly to each other, but the college lacked the research
conditions Wu needed. At a meeting in Boston, Wu met Lawrence and
expressed her frustration at being unable to do research. Lawrence then
recommended Wu to eight universities in the East, all of which accepted
her applications~\cite{ref1}. At that time a large number of physicists
were serving the war effort, and many universities also needed physicists.

In 1943, Wu went to nearby Princeton University, becoming the first female
lecturer in the university's history. But her work there was still not
research; it was teaching a group of naval officers.

\subsubsection{Columbia University and the Manhattan Project}

A few months later, again on Lawrence's recommendation, the part of
Columbia University participating in the Manhattan Project invited Wu for
an interview~\cite{ref1}. The Manhattan Project was the World War II
program to develop the world's first atomic bomb. The codename of this
division was the Substitute Alloy Materials laboratory (SAM). In March
1944, Wu joined Columbia University and worked in the first division of
SAM. The head of this division was John R.~Dunning~\cite{ref20}. It can be
said that the Manhattan Project brought Wu a research opportunity; she
became the only Chinese person participating in the Manhattan Project. In
fact, when Wu left Berkeley, the Manhattan Project had already begun, and
many of her teachers and classmates were involved; both of her advisors,
Lawrence and Segr\`e, were important figures in the Manhattan Project.
Clearly, the fact that Wu was not recruited at Berkeley was related to her
being a Chinese citizen.

American experimental research on nuclear fission began precisely at
Columbia University. In the 1930s, Dunning learned from Lawrence and built
a 37-inch cyclotron at Columbia. On January 25, 1939, Enrico Fermi,
Dunning, and their student Herbert Anderson verified nuclear fission in
this accelerator~\cite{ref22}. Fermi had just arrived in New York on
January 2, fleeing to the United States after receiving the Nobel Prize in
Stockholm (his wife was Jewish). 

Before Christmas 1938, in Berlin, Otto
Hahn and Fritz Strassmann, building on the work of the couple
J.~Joliot-Curie and I.~Joliot-Curie, discovered that bombarding uranium
nuclei with neutrons produced barium nuclei whose mass numbers are much
smaller than that of uranium. They told their Jewish colleague Lise
Meitner, who had just fled to Stockholm. During the Christmas holiday, she
and her nephew Otto Frisch, who was visiting from Copenhagen, gave the
physical explanation, pointing out that the uranium nucleus, after
capturing a neutron, undergoes fission. As early as 1935, Ida Noddack had
proposed the possibility of fission, but it was not taken seriously. On
January 6, Frisch returned to Copenhagen and discussed with Niels Bohr.
The next day, at the railway station, he gave Bohr a two-page draft; Bohr
was about to leave for a visit to Princeton. Bohr brought the news of
nuclear fission to Princeton. Lamb brought the news from Princeton to
Fermi. Thus came the January 25 experiment of Fermi, Dunning and Anderson,
in which they used a cloud chamber to verify that the fission products,
having such high energy, produce large light pulses. In fact, without
knowing it, they repeated the experiment Frisch had done on the 13th and
14th. Frisch, borrowing the English word for cell division, named it
``fission,'' and submitted two papers on the 16th.

\subsubsection{New contributions from old data}

In the very year Wu came to the East Coast, at the end of 1940, right at
Columbia University, Segr\`e, Lawrence and Fermi discussed the fission
possibility of plutonium-239. It was later precisely Segr\`e and Seaborg
who observed the fission of plutonium-239 at Berkeley~\cite{ref15}. On
September 27, 1944, as part of the Manhattan Project, the B nuclear
reactor at Hanford began operating, producing plutonium-239 from natural
uranium. This provided the material for the later stillborn atomic bomb
``Thin Man,'' for the first test explosion, and for ``Fat Man,'' the bomb
dropped on Nagasaki. 

After Hahn and others discovered nuclear fission, the
theoretical analysis of Leo Szilard and Fermi and the experimental
findings of Joliot-Curie and others showed that the neutrons produced in
nuclear fission induce fission in further uranium nuclei, thus giving rise
to a chain reaction. A key to both nuclear reactors and atomic bombs is
therefore the chain reaction, and a chain reaction needs a large number of
neutrons. 

But a few hours after the Hanford B reactor started running, it
stopped once it reached a certain power level. This was called
``poisoning.'' Fermi and John Wheeler found that this was because the
nuclear reactions produced xenon-135, which absorbed a large number of
neutrons; since neutrons are necessary to sustain the chain reaction, once
the neutrons were absorbed by xenon-135, the chain reaction lacked enough
neutrons and could not continue. So they needed data on the absorption of
neutrons by xenon isotopes. 

Segr\`e told them that the prewar work of Wu
and himself had obtained exactly these data. So Wu provided her 1939--1940
data on the neutron absorption cross section of xenon-135, making an
important contribution to solving the reactor ``poisoning'' problem. In
1945, Wu and Segr\`e published another paper using the experimental
results of those years~\cite{ref6}. So one of Wu's contributions to the
Manhattan Project was that her work as a doctoral student contributed to
the production of plutonium-239.

\subsubsection{Slow neutron effects and radioactive detectors}

Wu worked in a group led by William W.~Havens Jr., and her collaborators
also included James Rainwater. Both Rainwater and Havens were students of
Dunning. After the war, Wu, Havens and Rainwater all stayed at Columbia
University. They obtained their PhDs in 1946; their dissertations were
declassified and published in the \emph{Physical Review}, each with himself
as first author and the other as coauthor. In 1952, the two of them became
professors, while Wu became an associate professor. Rainwater did a
theoretical work on nuclear structure in 1950 and shared the Nobel Prize
in Physics in 1975. 

After the war, Wu, Dunning, Havens and Rainwater
declassified and published some of the work done in the Manhattan Project,
together with continuing research. I have checked the Web of Science and
found that they published a series of papers between 1946 and 1948: on the
one hand, about eight papers on the slow neutron effects on hydrogen and
other elements; on the other hand, about seven papers, mainly led by Wu,
on sensitive radioactive detectors used to detect $\beta$ rays (that is,
electrons), photons, and other particles. These researches reflect the
work Wu did in the Manhattan Project. Moreover, this work experience
deeply influenced Wu's later career. 

Laying a foundation in China,
receiving the guidance of masters and first-class research training at
Berkeley, and working at the frontier; after two years of teaching work and
then two years of work in the Manhattan Project, Wu laid the foundation
for her future series of precision experiments.

\subsection{Postwar research work}

\subsubsection{$\beta$ decay}

After the war, Wu also began to open up a new field: $\beta$ decay. She
studied the physics of $\beta$ decay, emphasizing comparison with theory,
and became a top expert on $\beta$ decay. Before the discovery of parity
nonconservation in weak interactions, Wu had already published more than
50 papers on $\beta$ decay, as well as papers closely related to $\beta$
decay, such as on electron capture---the capture of electrons by atomic
nuclei---which, although not $\beta$ decay itself, is closely related to
it. T.~D.~Lee once said that in the field of $\beta$ decay nobody could
compare with Wu~\cite{ref23}. Yet she only became an associate professor
in 1952~\cite{ref1}. Lee said that Wu became a full professor only in
1958, after the discovery of parity nonconservation~\cite{ref23}, which
probably also reflects the unfair treatment she received.

The most important work of Wu in this period was her 1949 verification,
together with her student R.~D.~Albert, of Fermi's theory of $\beta$
decay~\cite{ref24}. This theory is a great theory in the history of
physics and Fermi's greatest theoretical contribution; it generalizes
quantum electrodynamics to the weak interactions at lower energies. Starting
from Fermi's theory of $\beta$ decay, quantum field theory changed from
the formal theory originally proposed by Wigner and Pauli into a physical
theory, making the creation and annihilation of particles physical
concepts, and ultimately becoming the theoretical framework of particle
physics. At that time there were also theories competing with Fermi's
theory of $\beta$ decay, such as the theory of Konopinski and Uhlenbeck.
Wu found that the previous verification experiments had been done poorly:
the samples were too thick. In her own experiment, cobalt-60
($^{60}$Co) was attached to a thin layer. Her experiment was very careful
and ingenious; in addition, she had experience in building instruments and
skills in assembling and operating instruments. All of these greatly
helped her work, and these strengths were also very important factors in
her later success. In the words of Chen-Ning Yang: ``Fermi's theory proved
correct! Wu became the leading scientist in the field of $\beta$-decay
experiments''~\cite{ref25}.

\subsubsection{Electron--positron annihilation and quantum entanglement}

In the period before the discovery of parity nonconservation, Wu also had
some other work, relatively smaller in quantity, on electron--positron
annihilation. Electrons and positrons can form a hydrogen-like structure
of the kind formed by protons and electrons; this is called positronium.
When an electron and a positron meet, they annihilate. 

Wu's first work in
this area was, together with her student Irving Shaknov, an accurate
verification of the predictions of quantum electrodynamics~\cite{ref26}.
Looking back now, this work is closely related to an active field of
present-day physics, namely the quantum entanglement of photon
polarizations. When Wu and her collaborators did this research, it was in
order to verify the predictions of quantum electrodynamics, but in fact it
became a pioneering work of quantum entanglement. A later section of this
article is devoted to this work.

\subsubsection{Parity nonconservation}

Of course, Wu's most important work is the parity nonconservation
experiment that she and her collaborators carried out from 1956 to early
1957, known as the Wu experiment. In 1956, Chen-Ning Yang and Tsung-Dao
Lee jointly proposed that parity might not be conserved in weak
interactions, and suggested several experiments~\cite{ref30}. One of the
suggestions was the decay of polarized cobalt-60 nuclei; this suggestion
also benefited from discussions with Wu and others. 

Wu collaborated with
several low-temperature physicists of the US National Bureau of Standards
and completed the experiment on the decay of polarized cobalt-60 nuclei,
finding that parity is indeed not conserved~\cite{ref31}---of course a
revolutionary breakthrough. ``Polarized'' means that the spin is definite.
Whether parity is conserved shows up here in whether the numbers of decay
electrons emitted along and against the direction of the nuclear spin are
equal. The Wu experiment found that they are not equal. A later section is
devoted to the discovery of parity nonconservation.

\subsubsection{Continuation of the $\beta$-decay work and conserved vector current}

After the parity revolution, Wu mainly continued to work in $\beta$ decay
for many years. But there was also some other work; for example, in 1957
she published a paper on gas scintillation counters for detecting slow
neutrons. 

From the 1960s to the 1980s, she continued to publish many works
on $\beta$ decay, including pioneering work on double $\beta$ decay.
Double $\beta$ decay is still a frontier of particle physics today,
because if double $\beta$ decay occurs without neutrinos, it can prove
that the neutrino is a Majorana-type fermion (its antiparticle is itself,
so that the neutrino produced by one $\beta$ decay is immediately absorbed
by another $\beta$ decay). This has so far reached no conclusion, and
experiments are still being done. 
The most important work of Wu on $\beta$ decay in this period was her
1963 verification, with her students, of the so-called conserved vector
current theory.

In 1956, Lee and Yang proposed the possibility of parity
nonconservation, and then the experiment led by Wu discovered that parity
is indeed not conserved. So what exactly is the theory of weak
interactions? How is a theory of weak interactions to be given? How is
Fermi's theory of $\beta$ decay to be generalized and improved into a
general theory of weak interactions? At that time, three groups of
scientists proposed the vector--axial-vector theory, also called the
universal Fermi interaction theory. One of the groups was Feynman and
Gell-Mann. Their theory had a key assumption, called conserved vector
current, which explains why the coupling constants of different weak
decays (for example, $\beta$ decay and muon decay) are equal. This is
because the protons and neutrons in the atomic nucleus have to be
renormalized, producing some virtual particles, and these virtual
particles also participate in the weak interaction, so that in the end the
vector current is conserved, making the coupling constants of $\beta$
decay and muon decay the same. Gell-Mann pointed out that the conserved
vector current assumption leads to the so-called weak magnetism,
analogous to the magnetic moment difference between proton and neutron in
quantum electrodynamics, which can be directly measured in experiments
through the decays of $^{12}$B and $^{12}$N. But other people's
experiments were unsuccessful. In 1963, Wu, together with her students
Y.~K.~Lee and L.~W.~Mo, completed such an experiment~\cite{ref32},
confirming weak magnetism and thereby verifying the conserved vector
current, promoting the establishment of the electroweak unification
theory. Wu once summarized: ``The conservation of the vector current in
weak interactions has been experimentally confirmed and has become the
guiding principle of the contemporary gauge theories of strong and weak
interactions; it is a necessary consequence of the vector gauge
theory''~\cite{ref33}. As an experimental physicist, Wu stood at the
frontier.

\subsubsection{Work after 1970}

Wu kept pace with the times and also did much other work. As mentioned
above, in the 1970s Wu returned to electron--positron annihilation and did
some work. 

Wu also studied the techniques of nuclear orientation. In the
parity nonconservation experiment she led in 1957, a very important point
was to polarize the atomic nuclei---that is, the nuclei had to be
oriented, their spin directions fixed---which was achieved through
low-temperature techniques. Later, Wu specifically studied this technique
and its applications in nuclear physics, in particular to the study of
nuclear structure. 

In the late 1970s, she also did much work using the
M\"ossbauer effect to study hemoglobin or other materials. So Wu was also
a pioneer of biophysics. 

In the 1970s and 1980s she also studied the
so-called exotic atoms, in which another particle, such as a muon, a pion,
or other mesons, replaces one of the electrons, so as to study its
interaction with the atomic nucleus. Wu published many papers in this
area. 

Wu served as president of the American Physical Society in
1975--1976. Among her articles, one is her retiring presidential
address~\cite{ref34}. From it we can learn what American physicists were
doing at that time. Nuclear physics: understanding the charge distribution
of atomic nuclei through electron scattering; protons scattered by nuclei;
nuclei absorbing pions and transitioning to rotational highly excited
states; muonic atoms (a kind of exotic atom, in which a muon replaces an
electron in the atom) verifying quantum electrodynamics; parity
nonconservation in nucleon scattering; heavy-ion collisions studying
rapidly rotating nuclei and nuclear disintegration. Cosmic rays: possible
magnetic monopoles. Synchrotron radiation applied to biology, solid state
physics, and chemistry. Biophysics: adding heavy atoms into protein
molecules and using X-ray diffraction; regarding hemoglobin, the results
of the Columbia group using synchrotron radiation and M\"ossbauer spectra
revealed the differences of various situations. Solid state physics:
measuring local magnetic fields in solids with muons. Particle physics:
the $g-2$ experiment on muons testing lepton universality; positronium;
charmonium (J/$\psi$). 

In the fields mentioned above, Wu's group
participated in the research on exotic atoms; magnetic monopoles have not
been found to this day; the study of hemoglobin using M\"ossbauer spectra
was a result of Wu's group; the $g-2$ experiment on muons testing lepton
universality is a research field that continues to this day, with some
recent progress; charmonium (composed of a charm quark and an anticharm
quark) was discovered in 1974 by Samuel C.~C.~Ting's experimental group
and Burton Richter's group, and was named J and $\psi$ respectively; its
official name is J/$\psi$, and the two men shared the Nobel Prize in
Physics in 1976.

\section{Electron--positron annihilation and quantum entanglement}

In 1946, in order to verify quantum electrodynamics, John Wheeler
suggested studying the annihilation of positronium and detecting the
produced photons. The annihilation comes mainly from the spin singlet
state of positronium, that is, the quantum state with total spin 0;
therefore, if the orbital angular momentum is also 0, the total angular
momentum is 0, so that the linear polarization directions of the two
photons moving in opposite directions produced by the annihilation must be
mutually orthogonal. In today's language, these two photons are quantum
entangled. 

Wheeler considered that each photon enters a crystal
separately, is scattered by an electron, changes its direction of motion,
and is then detected separately. After being scattered, the direction of
each photon has various possibilities. He calculated the asymmetry
(difference divided by sum) between the probability that the scattering
directions are perpendicular and the probability that they are identical,
for the case in which the scattering angles of the two photons (their
deviations from the pre-scattering directions) are equal. The asymmetry
depends both on the scattering angle and on the difference of the
azimuthal angles of the two photons. The groups of J.~C.~Ward and M.~Pryce,
and of H.~Snyder, S.~Pasternack and J.~Hornbostel, each made further
careful calculations. 

Before Wu, some people had already done experiments,
but none of them was done well. In 1950, the photon detectors of Wu and
Shaknov were ten times more sensitive than those of others; they settled
the question once and for all, carrying out the experiment with very good
agreement with the theoretical value~\cite{ref26}. Seen today, this
experimental result shows that the two photons are indeed quantum
entangled; that is, the quantum state of the two photons is a whole and
cannot be decomposed into separate, mutually independent quantum states of
the individual photons.  
In 1935, Albert Einstein, Boris Podolsky and Nathan Rosen proposed that
quantum mechanics does not satisfy the so-called local realism. Local
realism is analogous to classical probability theory: behind the
probabilities there is an objective reality, although we do not know the
values of certain variables. Can quantum mechanics also be reduced to such
a situation? Einstein said no. But he felt that local realism always holds
and can never be violated, so he said that quantum mechanics has problems
and is not yet a complete theory. Their argument used quantum entangled
states, although they did not use the term ``quantum entanglement.'' After
their paper was published, Erwin Schr\"odinger coined the term ``quantum
entanglement.''

In 1957---the year in which parity nonconservation was discovered---David
Bohm and his student Yakir Aharonov pointed out~\cite{ref27} that the
experiment of Wu and Shaknov had realized an entangled state of photon
polarizations. Bohm and Aharonov used ``correlation'' to denote quantum
entanglement and proved that if the photons were not entangled, the
experimental result of Wu and Shaknov could not have appeared. This is why
this work of Wu is closely related to quantum entanglement. The experiment
of Wu and Shaknov was the first experimental realization of a definite,
spatially separated quantum entangled state.

In the 1960s, John Bell proposed an inequality that is always satisfied by
local realism, later called the Bell inequality, while some entangled
states in quantum mechanics violate the Bell inequality. Therefore, if
experiments prove that the Bell inequality is indeed violated, in
consistency with quantum mechanics, that means local realism has problems.

In order to test the Bell inequality, the experimental setup needs to
satisfy certain conditions: the polarization directions measured on the two
sides must be neither parallel nor perpendicular. The directions measured
in the setup of Wu and Shaknov were parallel or perpendicular to each
other, so it could not be used to test the Bell inequality.

In 1975, Wu decided to return to this field and, together with two
students, L.~R.~Kasday and J.~D.~Ullman, measured the cases in which the
two directions are neither parallel nor perpendicular, obtaining
experimental results~\cite{ref28}. They hoped to test the Bell inequality.
But these results could not be used to test the inequality, because the
photons here were detected through Compton scattering, and after Compton
scattering the flight direction of a photon and its polarization direction
are not in one-to-one correspondence; rather, there is a probability
distribution. Nevertheless, the experimental results demonstrated quantum
entanglement. If two extra assumptions are made---(1) polarization can be
perfectly measured, and (2) the quantum-mechanical formula for Compton
scattering is correct---then the experimental results are consistent with
quantum mechanics and inconsistent with the Bell inequality. 

Later,
research on entangled photons used low-energy photons, whose polarization
can be measured directly with polarizers, whereas high-energy photons can
burn through polarizers. Now quantum information science is flourishing,
and low-energy photons are one of the main systems. 

I have given a more
detailed introduction to this part of Wu's work~\cite{ref29}.

\section{The discovery of parity nonconservation}

\subsection{The $\theta$--$\tau$ puzzle and strange particles}

In 1956, a puzzle at the frontier of particle physics was the
$\theta$--$\tau$ puzzle. $\theta$ and $\tau$ seemed to be two strange
particles (strange particles are a class of particles having a property
called ``strangeness,'' which is conserved in the sum in processes governed
by the strong and electromagnetic interactions), with the same mass and
the same lifetime, but with different decays: they decay respectively into
2 and 3 pions. The intrinsic parity of each particle is represented by 1
or $-1$, and the total parity of the decay products is the product of the
parities of the individual particles. The parity of each pion is $-1$;
therefore, if it is assumed that parity is conserved in the decay process,
it can be deduced that the parities of $\theta$ and $\tau$ are 1 and $-1$
respectively---they are not the same. So there were two possibilities. One
possibility is that the two particles are actually the same kind of
particle, but parity is not conserved; the other possibility is that parity
is conserved and the two particles $\theta$ and $\tau$ are indeed
different---but then it is hard to understand why their masses and
lifetimes are completely the same.

$\theta-\tau$ puzzle was one of the foci of the discussions at  the 6th Rochester Conference (this series of
conferences was later called the International Conference on High Energy
Physics) from April 3 to 6, 1956. On the last day, Yang gave an introductory  talk on strange particles. Afterwards,
Feynman   asked, on behalf of M.~Block, about the first possibility mentioned
above. Yang said that he and Lee had looked into the matterm without arriving at any definite  
definite conclusion~\cite{ref35}. In his 1986 recollections, Lee also
confirmed this, and said that they had considered at the time that if one
assumes parity nonconservation to occur only in the weak decays of
$\theta$ and $\tau$, then the measurable effect is exactly the already
observed phenomenon~\cite{ref36}.

One of the production channels of $\theta$ is the collision of a $\pi^-$
with a proton. This collision can produce the strange particles
$\Lambda^0$ and $\theta^0$, and $\Lambda^0$ then decays into a $\pi^-$ and
a proton. At that time there was much discussion about the angle between
the production plane and the decay plane of $\Lambda^0$. 

The research group
of J.~Steinberger at Columbia University did an experiment on this process
at Brookhaven National Laboratory, but  ``No large anisotropics in the angular correlation of production and decay were found''; the paper has a
note: ``We wish here to acknowledge some very helpful discussions with
T.~D.~Lee on these questions, and a communication from
R.~Karplus''~\cite{ref37}. This paper was received on June 15, 1956, and
published on September 15; it was not cited by the Nobel paper of Lee and
Yang (which was received a week later, on June 22, published on October 1,  and won the Nobel Prize in October 1957)~\cite{ref38}.

\subsection{The theoretical breakthrough of Lee and Yang}

At that time Yang was at the Institute for Advanced Study in Princeton;
starting on April 17 he was visiting Brookhaven National Laboratory for a
long term, while Lee was at Columbia University. Their idea was as
follows~\cite{ref1,ref2}: dissociate  the parity situations of two kinds
of processes---one is the particle production process governed by strong
interactions, in which parity is indeed conserved; the other is the
particle decay process governed by weak interactions, in which whether
parity is conserved needs to be tested. Extend the $\theta$--$\tau$
puzzle into a universal problem of weak interactions, that is, a problem
of the whole weak interaction; so they examined the possibility that
``parity is conserved in strong and electromagnetic interactions, but
perhaps not conserved in weak interactions,'' in which case knowledge
could also be gained by studying other weak interaction processes. If the
weak interaction violates parity conservation, then $\theta$ and $\tau$
can be the same particle, just decaying into final states of different
parity, and the $\theta$--$\tau$ puzzle is readily solved. 

They sorted out 
the threads of the problem and turned to study other systems dominated by
weak interactions, because this is a universal problem of the weak
interaction. The most studied process in weak interactions is $\beta$
decay, so they studied whether parity is conserved in $\beta$ decay. This
was a major strategic shift and played a key role in the final victory.

First, they went to check the previous experiments on $\beta$ decay: had
any of them settled whether parity is conserved? They made concrete
theoretical calculations: in the weak interaction, parity-nonconserving
terms are added on top of the parity-conserving terms, and then the
observables of the previous experiments are calculated, in particular the
distribution of the electrons emitted in the decay. 

C. S. Wu was also at Columbia
University. Lee went to discuss with her, and Wu lent Lee the collection
of papers on $\beta$ decay edited by K.~Siegbahn~\cite{ref36}. 

Yang had studied angular correlations in $\beta$ decay in his PhD thesis work, and 
collaborated with Jayme Tiomno in 1950 to study $\beta$ decay, and the
experience and results both came in handy. In the Nobel paper of Lee and
Yang, when discussing the distinction between parity conservation and
nonconservation, they cited the Yang--Tiomno paper~\cite{ref39}. 

The
calculations of Yang and Lee showed that whether parity is conserved or
not does not affect the results of the previous experiments, so those
experimental results cannot serve as evidence on whether parity is
conserved. Yang recalled in 1983 that he gave a seminar  at
Brookhaven, and W.~Selove asked why the previous experiments could not
prove whether parity is conserved in $\beta$ decay. A day or two later,
Yang and Lee studied this question together and realized that the physical
quantities measured in the previous experiments were all scalars, which
always remain invariant under spatial inversion and do not involve
pseudoscalars; therefore the previous experiments had never really tested
whether parity is conserved. If the physical quantity measured
experimentally is a pseudoscalar, whether it is invariant under spatial
inversion depends on whether parity is conserved---and this is what the
experiment needs to test~\cite{ref35}. 

Lee recalled in 1986: ``Once we stopped calculating and started to  think, within a very short time it was clear that the reason for this lack of evidence was the simple fact that nobody had made any attempt to observe a physical pseudo-scalar from an otherwise seemingly right-left symmetrical arrangement!''~\cite{ref36}.

They noticed that one pseudoscalar is the helicity, or the
spin--momentum correlation: the average value of the component of a
certain momentum along a certain spin direction. If parity is conserved,
the helicity is 0; if parity is not conserved, the helicity is nonzero.
They thought of a simple verification method: for a nucleus with a given
spin (called a polarized nucleus), measure whether the numbers of electrons
it emits in its $\beta$ decay upward and downward are the same. As shown
in Figure~1, the two processes, toward the upper right and toward the
lower left, are parity transforms (P) of each other; if parity is
conserved, the two processes have equal probabilities---that is, when many
such nuclei emit many electrons, the numbers of electrons emitted in these
two directions are equal. Experimentally, one can measure the asymmetry,
defined as the difference of the two electron numbers divided by their
sum.

\begin{center}
\includegraphics[width=0.85\textwidth]{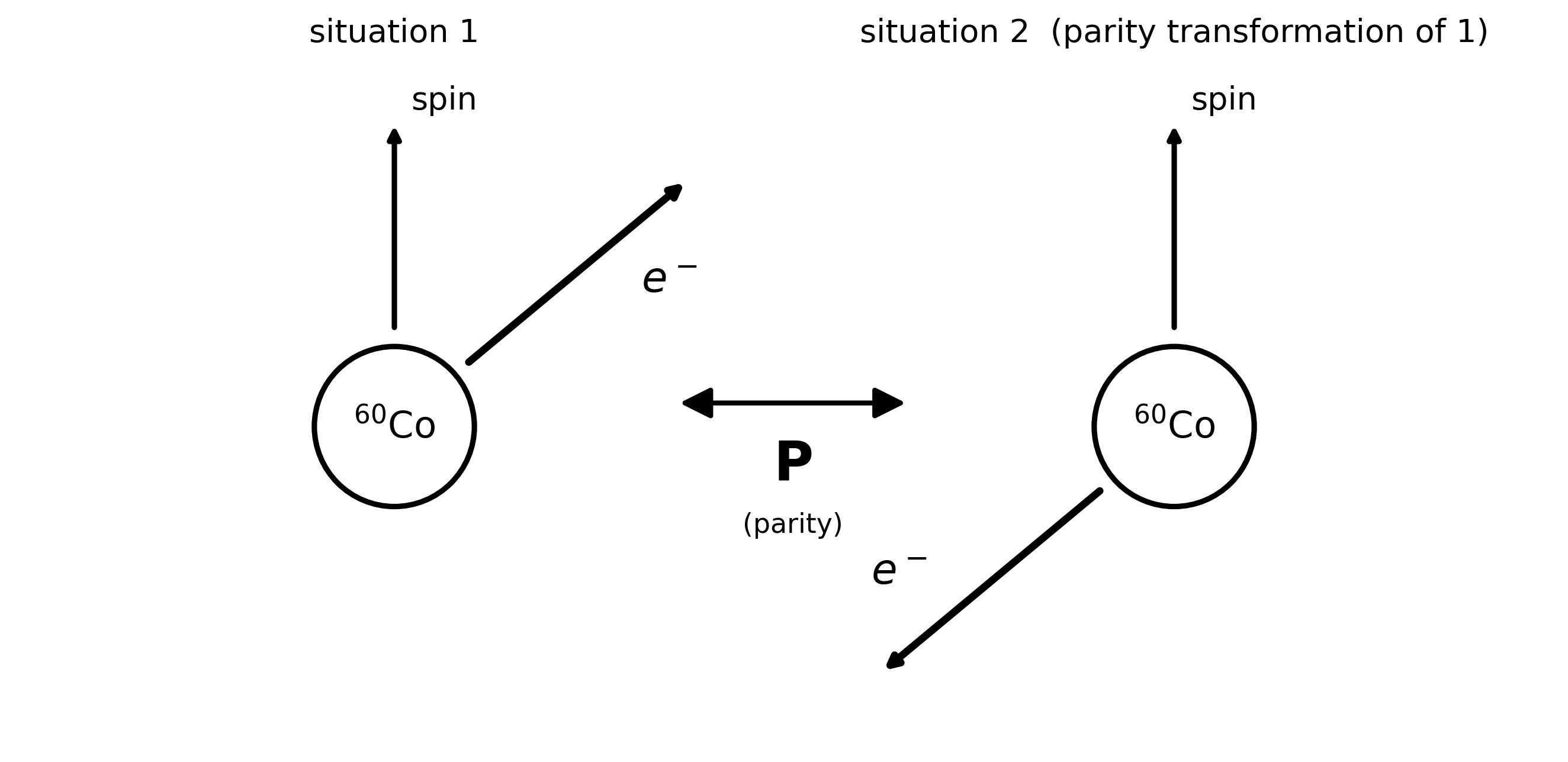}\\[4pt]
\parbox{0.92\textwidth}{\small\textbf{Figure 1.} $\beta$ decay of a
polarized nucleus. In the left and right situations, the electrons
($e^-$) are emitted in opposite directions; the two situations transform
into each other under the parity (P) transformation. }
\end{center}

At Brookhaven National Laboratory, Maurice Goldhaber suggested to Yang 
using the $\beta$ decay of polarized cobalt-60 nuclei to do this
experiment, because a low-temperature physics group at Oxford University
had achieved polarization with low-temperature techniques a few years
earlier~\cite{ref35}. 

At Columbia University, Lee again went to discuss
with Wu and asked her whether anyone had measured such pseudoscalars as
the helicity. Wu said no, and suggested using polarized cobalt-60 nuclei,
because she had been following this technique for several years, and the
spin properties of cobalt-60 would not reduce the possible asymmetry in
the decay~\cite{ref41}. In the 1980s, Lee recalled the first discussion
with Wu, at which Wu lent him the book; and the second discussion, about
the measurement of the spin--momentum correlation~\cite{ref36}. So Wu's
1973 recollection about the discussion of pseudoscalars refers to the
second time; she did not mention the first, book-lending, meeting~\cite{ref41}.

Thus polarized cobalt-60 became a possible experimental system discussed
in the paper of Yang and Lee. They also discussed mesons and hyperons as
possible experimental systems~\cite{ref38}. First, parity nonconservation
would give the $\Lambda$ hyperon an electric dipole moment. Second,
consider a pion hitting a proton, producing a $\Lambda$ hyperon, which
then decays into a pion and a proton; form the triple product of the
momenta of the incident pion, the $\Lambda$ hyperon, and the product
pion---this is a pseudoscalar---and measure whether its distribution of
values is symmetric; in this way one can test whether parity is conserved.
Inspired by a certain discussion~\cite{ref1}, Yang added a third
experiment: consider a $\pi$ decaying into a $\mu$, which then decays into
an electron; if parity is not conserved, the spin of the $\mu$ is mostly
along the direction of motion, so that, analogously to a polarized
nucleus, the electron distribution is also asymmetric. They also mentioned
similar cascade processes, in which one particle first decays into another
particle, which then decays into a proton. 

In close scientific
collaboration, collaborators often make no distinction between ``mine''
and ``yours''; an assertion uttered by one person may rest on the ideas
and opinions of the collaborators, and an objection by one person may
function like one's own careful deliberation---one may even deliberately
raise an objection for the sake of thoroughness, which is called playing
``devil's advocate.''

\subsection{The preparation of the Wu experiment}

After Wu suggested using polarized cobalt-60, she immediately realized
that this experiment was a golden opportunity for a $\beta$-decay
experimentalist, not to be given up; even if the experiment turned out to
show that parity is conserved, it would still be meaningful, because it
would give an upper limit on parity violation. She also felt that she had
to do this experiment immediately, before the rest of the physics
community realized its importance. For this she gave up her plan to attend
an international conference in Geneva and then travel back to the Far
East, letting her husband Chia-Liu Luke Yuan go alone---even though this would have
been her first return to China after 20 years abroad~\cite{ref41}. 

Then
she began to prepare the experiment. She noticed that a new edition of the
nuclear data had changed the spin of cobalt-60; if this was true, it meant
that cobalt-60 was not as suitable for testing whether parity is conserved
as she had originally considered. Through experiments, she and her
assistant determined that the new spin value was wrong and the original
one was right. This also reflects Wu's scientific spirit: she did not
follow the crowd. 

Wu also consulted colleagues in the low-temperature
group of her department, in particular the graduate student Bruce Biavati,
about low-temperature techniques; Bruce was the husband of her graduate
student Marion Biavati~\cite{ref41}.

The method of polarization is to embed the cobalt-60 atoms in a
paramagnetic crystal---specifically, a cerium magnesium nitrate (CMN)
crystal. At low temperature, a rather weak magnetic field aligns the
unpaired electrons in the paramagnetic crystal along a certain direction,
so that, through the hyperfine interaction, the spins of the atomic
nuclei are fixed in this direction. This is the so-called Rose--Gorter
method. The low temperature is achieved through adiabatic demagnetization,
because in the adiabatic case the temperature is proportional to the
magnetic field. The degree of polarization is detected through the
anisotropy of the $\gamma$ rays produced in the $\beta$ decay. Wu found
that this experiment faced two challenges: one was to put the electron
detector to work inside a cryostat at liquid-helium temperatures, and the
other was to place the cobalt-60 in a thin surface layer of a CMN crystal,
with the polarization maintained long enough~\cite{ref6}. In other words,
the low-temperature technique had to be effectively combined with $\beta$
decay research. 

Wu had invited Richard Garwin to collaborate on this
experiment, because he was working on demagnetization refrigerators. But
Garwin did not accept, being busy with the superconducting computer
project (in 2022 I discussed with Garwin his work in the process of the
discovery of parity nonconservation)~\cite{ref42}. Garwin was an
experimental student much appreciated by Fermi~\cite{ref43}, a classmate
of Yang and Lee. After graduating in 1949 he stayed on as a faculty
member; the ``Garwin coincidence circuit'' he invented during his
doctorate was widely used in the industry (and would also play a role in
the parity nonconservation experiments he later participated in). In 1952,
at Teller's request, he designed the first hydrogen bomb; at the end of
1952 he joined the IBM Watson research laboratory, turning to
low-temperature physics and other fields, while also being an adjunct
professor at Columbia University.

On June 4, 1956, Wu phoned Ernest Ambler at the National Bureau of
Standards (NBS) in Washington, inviting him to collaborate, and Ambler
enthusiastically accepted~\cite{ref41}. A few years earlier, when the
low-temperature physics group led by Nicholas Kurti at Oxford University
achieved the low-temperature polarization of cobalt-60, the first author
of the paper was precisely Ambler, who was Kurti's graduate
student~\cite{ref44}.

From June to July, Wu and her graduate student Marion Biavati did some preparation
work, including testing the $\beta$ detectors and considering many
technical problems, such as which scintillation counter was suitable, the
shape of the light-guide head, how to lead the organic-glass light pipes
out of the cryostat, whether the counters could be left inside the
cryostat, how the magnetic field would affect the counting, and so
on~\cite{ref41}. During this period, the paper of Lee and Yang was
received on June 22.

On July 24, Wu wrote to Ambler, informing him of the
progress of the experiment on the detection of $\beta$ particles at liquid
helium temperatures. On the 31st, Ambler mailed a rough drawing of the
cryostat and then went on vacation for two weeks. In August, Wu again
studied the effects of the magnetic field on the $\beta$ counting and the
scattering of $\beta$ particles by the CMN crystals~\cite{ref41}. Ambler
also did some preparation work and visited Wu on August 28~\cite{ref45}.

In mid-September, Wu went to the National Bureau of Standards in
Washington to meet Ambler. R.~P.~Hudson, R.~W.~Hayward and D.~D.~Hoppes
later also joined the collaboration. Hudson was Ambler's supervisor and
was also a student of Kurti. On Wu's third trip to the Bureau of
Standards, she brought two CMN crystals embedded with cobalt-60 nuclei:
one was thin, with the cobalt-60 nuclei uniformly distributed; the other
was thick, with the cobalt-60 nuclei embedded only at the
surface~\cite{ref41}. The anisotropy distribution of the photons emitted
by the former would give information about the polarization of the
cobalt-60 nuclei, while the distribution of the electrons emitted by the
latter would give the parity information.

\subsection{The course of the Wu experiment}

On October 1, the cryostat and light pipes prepared by Wu and her graduate
students at Columbia University were brought to the Bureau of Standards in
Washington, and the experiment began~\cite{ref45}. Several demagnetization
runs were made in October. The whole collaboration made great efforts. Wu 
and the Biavati couple often came to the Bureau of Standards to participate
in the experimental work.

In early December, the polarization of cobalt-60 in the thick CMN crystal
was achieved, but the polarization of cobalt-60 in the thin CMN crystal
could not be achieved. To solve this problem, they decided to put the thin
CMN crystal into a ``house'' made of a large CMN single crystal. At
Columbia University, with the help of information found by the chemistry
assistant Herman Fleishman, Marion Biavati and Wu grew the needed
crystals~\cite{ref41}. On December 13, at the Bureau of Standards, the
``house'' was made with these crystals, and Wu personally analyzed the
measurement data~\cite{ref45}.

Wu recalled in 1973~\cite{ref41} that in
mid-December 1956 the collaboration saw for the first time a large
asymmetry signal, that is, the numbers of electrons emitted upward and
downward were very different. But Wu held that before announcing the
result to the outside, systematic verification was needed to rule out
other factors. One Thursday, passing Lee's office in the Columbia physics
building, she met Lee and Yang, who asked her about the experiment. She
told them the effect was large and repeatable, but stressed that it was
only a preliminary result. Yang asked whether anyone had calculated the
interference of the Gamow--Teller interaction term and the Fermi
interaction term. Wu said that Morita in her group had calculated it, and
she was very glad that the $\beta$ decay of cobalt-60 is purely of the
Gamow--Teller type; otherwise the observed asymmetry would have been
greatly reduced. A week later, the collaboration began to rule out other
possible factors. 

According to the collaboration's logbook~\cite{ref44},
on December 22, with Wu present, the collaboration observed some signs of
anisotropy in the $\beta$ decay, but these could not yet be repeated.

Wu 
recalled in 1973 that on Christmas Eve 1956 she phoned Lee from the New
York railway station, telling him that a repeatable asymmetry had been
obtained in the experiment~\cite{ref41}; Lee also said, ``I remember it
extremely clearly; that was Christmas Eve''~\cite{ref23}. Wu's
recollection here is somewhat off and has been questioned~\cite{ref45},
because it did not snow on Christmas Eve, and the experiment's logbook has
no work records for the 23rd to the 26th. But this may just be a small
error of memory; Wu may have taken the train for some other reason, and
the specific date may also have been the 22nd or the 23rd. Judging by the
collaboration's logbook, the phone call should have reported the anisotropy
signs observed on the 22nd.

On December 27, the collaboration finally observed a definite $\beta$-decay
asymmetry, that is, a sign of parity nonconservation. Wu was not present at
the time. Hudson recalled that on the 28th, Ambler phoned Wu, and Wu in
turn passed the news to Lee and Yang~\cite{ref45}. 

Garwin recalled in 
1973: ``Much of the physics and direct communication in the Physics
Department at Columbia takes place around the lunch table
of a Chinese restaurant on Fridays. It was at such a luncheon, toward
the end of December 1956, that we learned of the positive results
indicating nonconservation of parity in the cobalt-60 experiment
by of Professor Wu.''~\cite{ref46}.  Then he also mention January 4 lunch, which he missed. 

The Friday at the end of December was exactly
December 28; so if the recollections of both Hudson and Garwin are
correct, it can be inferred that Wu got the news from Ambler's phone call
on December 28, and her colleagues may have learned of the sign of parity
nonconservation at that day's lunch. Garwin said in a 1996 email that on
December 28, Wu briefly reported the experimental result to
people~\cite{ref45}.  But when I asked Garwin in 2022 whether the December
28 lunch already had the news of the positive result of Wu's experiment,
he said: ``I don't know.'' So the claim of ``late December'' may also have
been written carelessly, actually referring to January 4. Lederman also
said in a 1996 email that at the 1956 Christmas party, people talked about
Wu'{}s experiment, and Lee attended~\cite{ref45}. This ``Christmas party'' may also have been the January 4 lunch. 

Yang recalled in 1983: ``The Columbia-Bureau of Standards experiment under C. S. Wu was progressing satisfactorily during the fall of 1956. She shuttled back and forth between New York City and Washington and kept us informed of the progress of the experiment. Around Christmas she finally said they were getting an asymmetry indicating that parity was not conserved in p decay, but she warned that it was very preliminary and therefore we should not spread any rumors. We didn’t, but rumors
somehow were generated anyway and we answered an alarming number of phone calls asking for and/or offering information.
After additional checks verified their preliminary results, Wu and her group lifted the veil of secrecy and a shock wave swept through the physics community. That was around New Year’s Day, 1957.''~\cite{ref35}.

From January 2 to 12, 1957, Wu was at the Bureau of Standards~\cite{ref44}.
On January 4, based on the experimental results, Wu calculated that the
asymmetry parameter was almost $-1$; that is, the overwhelming majority of
the electrons moved in the direction opposite to the polarization direction
of the cobalt-60. 

Wu must have informed Lee and Yang of the result
immediately that day, because Lederman recalled that on January 4, Lee
presented at the Friday colleagues' lunch that the effect of the Wu
experiment was large~\cite{ref47}.  So if there had already news on December 28, the news on January 4 was an enhancement. 

Yang said in 1983:  "On January 5 I sent a cable to Oppenheimer, who
was vacationing in the Virgin Islands: “Wu’s experiment yielding large asymmetry
showing G equal to G ’. Therefore neutrino is a two component wave function.” He
cabled back “Walked through door,” referring to a talk of mine in 1956 in which
I had likened the situation in 1956 of the high-energy physicists to that of a man in
a dark room. He knows that in some direction there is a door. But in which direction?"~\cite{ref35}. 

Recently I obtained a photograph of this
cable (Figure~2). The body of the telegram contains one more sentence:
``This a pure screw. Greeting.'' A ``pure screw'' means that the neutrinos
are all left-handed, their helicity always equal to the value of the
momentum, and the antineutrinos are all right-handed, their helicity
always equal to the negative of the momentum value. This is the
two-component theory of the neutrino.

\begin{center}
\includegraphics[width=0.85\textwidth]{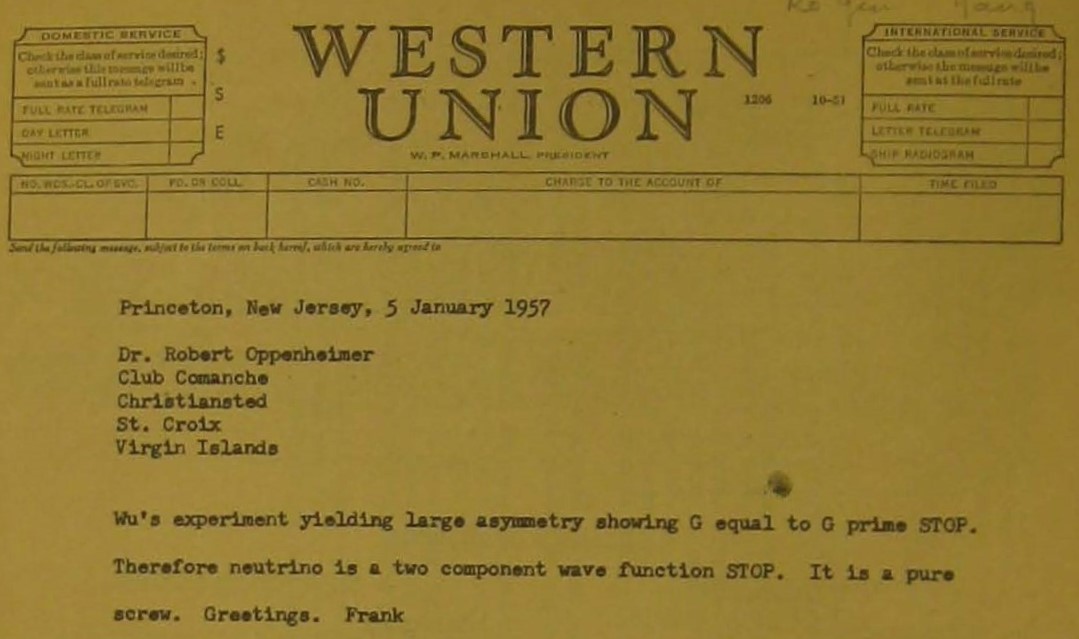}\\[4pt]
\parbox{0.92\textwidth}
{\small\textbf{Figure 2.} The telegram from C.~N.~Yang
to J.~R.~Oppenheimer on January 5, 1957.}
\end{center}

The result of the Wu experiment
shows the correctness of the two-component theory of the neutrino. Yang
and Lee had already worked out, in the summer, the two-component neutrino
theory under the premise of parity nonconservation, but they did not
submit it, because experimentally it was still unknown whether parity is
conserved. Now they submitted this article, which was received on January
10~\cite{ref48}. On the other hand, according to the analysis of the three
discrete symmetries (parity, time reversal, and charge conjugation, that
is, particle--antiparticle) just completed by Lee, Reinhard Oehme and
Yang, the large parity asymmetry found by the Wu experiment also shows
that charge conjugation symmetry is likewise violated. Their theoretical
paper was received on January 7~\cite{ref49}. Therefore, the Wu experiment
not only discovered that parity is indeed not conserved, but also promoted
the theoretical work of Yang and Lee.

\subsection{Aftermath}

As mentioned above, the paper of Yang and Lee also suggested using the
cascade decay process in which a $\pi$ decays into a $\mu$, which then
decays into an electron ($\pi$--$\mu$--$e$); parity nonconservation would
then lead to an asymmetric distribution of the electrons as well. They
urged Lederman to do this experiment, because at Columbia University's
Nevis Laboratory he often dealt with this process. Lederman was not very
willing, because he was busy with other experiments, and also because he
worried that the parity-violation effect would be small, and even smaller
in the cascade decay~\cite{ref36}. When Yang met Lederman at Brookhaven
National Laboratory, Lederman even joked that if he had a bright  graduate
student slave, he would  do it~\cite{ref35}.


Lederman recalled January 4 Friday lunch in 1994: 
"Lee reiterated the key information: the effect Wu was observing was large, more than ten times larger than expected. The data were rumored, tentative, and therefore very preliminary but $cdots$ if the effect was that large, it was just what we would expect if neutrinos were two-component $\cdots$  
From Lee's talk at Brookhaven in August I remembered that the effects produced by the suggested violations of parity when pions and muons decayed were assumed to be minuscule."   On the evening, he was driving to the Nevis Laboratory: "It was somewhere on this road that the implications of the 'big effect' possibility dawned upon me \ldots Suddenly, my usual Friday night calm was destroyed by the thought that we could trivially do the experiment. My graduate student, Marcel Weinrich, had been working on an experiment involving muons. His setup, with simple modifications, could be used to look for a big effect."

In Garwin's 1973 recollection, after the ``late
December'' claim mentioned above, he wrote further: ``On Friday, January 4, I had been at Poughkeepsie and missed
our weekly luncheon. Shortly after I returned home around
8 o’clock, I received a phone call from Leon Lederman. He quickly
told me that he had thought of a way to obtain a beam of polarized
muons by taking advantage of the well-known fact that muons emitted
forward from a beam of pions in flight have higher energy and
range than those emitted backwards ~\ldots Thus there was the possibility, if
parity was really not conserved, that these muons in our standard
beams were already polarized! Leon continued by saying that if we
could think of a reliable way to measure the asymmetry of the emitted
electrons from these muons, then we could actually do the experiment!
I suggested that we meet at the cyclotron in fifteen minutes,
and Leon quickly agreed.~\cite{ref46}. 

That evening, Lederman, Garwin and Weinrich
immediately started the experiment. That night was mainly spent groping
for the experimental method. At 6 a.m., the machine stopped because the
weekend had arrived. On Monday the machine was under maintenance again
during the day, and they only started data collection at midnight. At 3
a.m., still seeing no sign of parity violation, Lederman went home. But
three hours later, parity nonconservation emerged with 22 standard
deviations, proving parity nonconservation~\cite{ref46}. Lederman
immediately phoned Lee: ``The law of parity is dead.'' This was 6:00 a.m. on the
8th~\cite{ref47}.

Now a crisis appeared: the Wu experiment had advanced the theory of Yang
and Lee and had triggered the $\pi$--$\mu$--$e$ experiment; the result of
Garwin, Lederman and Weinrich was already out, but the Wu experiment
itself had not yet completed its final confirmation! This period was the
most tense stage for the collaboration, but the collaboration did not
slacken until the other factors were excluded and the result was fully
confirmed. In the early morning of the 10th they celebrated the parity
violation. In the following two days, further control experiments were
done. On the afternoon of the 12th, the collaboration finalized the
paper~\cite{ref45}. 

On the morning of the 13th~\cite{ref45}, in Room 831
of the Columbia physics building~\cite{ref22}, Wu, Ambler, Hayward,
Hudson, Garwin, Lederman, Lee and Yang held a meeting, chaired by the
Columbia physics doyen I.~Rabi.

On January 15, Columbia University called
a press conference in Rabi's office, chaired by Rabi, with Wu, Ambler,
Hayward, Hudson, Garwin, Lederman and Lee attending. The next day, the
\emph{New York Times} reported it with a front-page headline. The papers
of the two groups were submitted on January 15 and published back to back
on February 15, with the article of Wu's group appearing first. The paper
of Wu's group was drafted by Wu herself; she put her own name first.
Regrettably and unfairly, the graduate students the Biavatis were not
named as authors, and Marion was later made to change the topic of her
dissertation.

That parity nonconservation in weak interactions was first discovered by
Wu'{}s group is a fact. The Garwin--Lederman--Weinrich experiment was done
only after they knew Wu'{}s result. Their paper ends with the statement:
``We are also indebted to Professor
C. S. Wu for reports of her preliminary results in the
Co experiment which played a crucial part in the
Columbia discussions immediately preceding this
experiment."~\cite{ref50}. In 1997, Garwin and Lederman reaffirmed
that their experiment was inspired by Wu's Friday-lunch report on January
4 and was carried out from that evening to January 8, and they also
testified that Wu was the initiator of the cobalt-60 experiment~\cite{ref51}.
The ``Wu's Friday-lunch report'' mentioned here should actually be Lee's report,
since Lederman's book describes it in detail, and Wu was in Washington in
those days. 

In addition, Valentine Telegdi and Jerome Friedman of the
University of Chicago had independently been doing the $\pi$--$\mu$--$e$
experiment since the summer, but they progressed slowly. Their detection
was based on the emulsion method, while the detection of the
Garwin--Lederman--Weinrich experiment was based on Garwin's coincidence
counter and other electronics. After learning the news about the Wu
experiment and the Garwin--Lederman--Weinrich experiment, Telegdi and
Friedman hurriedly submitted their paper, but the confidence was not
sufficient, so after improvement it was published one issue
later~\cite{ref52,ref53}.

In 1957, Lee, Yang, Steinberger, Gerald Feinberg, P.~Kabir and
collaborators carefully analyzed the parity problem in hyperon
decay~\cite{ref54}. Then the Steinberger group experimentally confirmed
that parity is indeed not conserved in hyperon decay~\cite{ref55}. The
theoretical paper cited the 1956 paper of the Steinberger group, while the
experimental paper, conversely, did not cite it.

From 1957 to 1958, some double-scattering experiments on $\beta$-decay
electrons also showed parity nonconservation. N.~Mott pointed out in 1928
that, because of the spin--orbit coupling, when electrons are successively
scattered by two Coulomb fields, the scattering cross section is
proportional to the scalar product of the spin with a vector determined by
the electron source and the two scattering points; this is a
pseudoscalar, so its inequality in the two opposite directions represents
parity nonconservation.

In 1958, Goldhaber, L.~Grodzins and A.~Sunyar used the longitudinal
polarization of the neutrino to study the degree of parity nonconservation.
Grodzins wondered whether early experiments on $\beta$ electrons might
actually have already shown parity nonconservation. He found~\cite{ref56}
that a series of experiments on the double scattering of $\beta$ electrons
by R.~Cox and his student C.~Chase from 1928 to 1930 indeed already showed
parity nonconservation~\cite{ref57}. They used $\beta$ electrons emitted
by radioactive radium. But these works were too far ahead of their times,
beyond the physics of that era, and were ignored.

\subsection{A summary on parity nonconservation}

In 1956, Yang and Lee found through concrete calculations that no previous
experiment had proven whether parity is conserved in weak interactions,
and pointed out several classes of key weak-interaction experiments to
test whether parity is conserved in weak interactions; but they did not
say that parity is definitely conserved or definitely not
conserved~\cite{ref22}. In fact, they also proposed at the time, within
the parity-conservation framework, parity doublets to solve the
$\theta$--$\tau$ puzzle. Whether parity is conserved needed to be
adjudicated by experiment. 

For a long time, parity conservation had
intuitive appeal and was regarded as natural, sacred, and very useful, in
particular in nuclear physics. Therefore the paper of Lee and Yang met
with general disdain, objection, and even ridicule~\cite{ref57}. Wu's
decision to do the cobalt-60 $\beta$-decay experiment required great
courage. If the paper of Lee and Yang had given a clear theoretical
prediction on whether parity is conserved, many people would instead have
rushed to do the experiment. 

Wu's initial decision to do the experiment,
and her insistence on continuing to verify the Wu experiment to completion
after the result of the Garwin--Lederman--Weinrich experiment came out,
both embody Wu's great scientific spirit. The contributions of the
collaborators were indispensable and very important; they had various
kinds of unpleasantness and grievances against Wu~\cite{ref1}; Wu was not
familiar with low-temperature techniques, she was unfair to the graduate
students participating in the parity work, and her recollections also had
various problems~\cite{ref44}. But the most important fact is that Wu
initiated, organized and led this experiment; she was the soul of the
experiment. Therefore it is fitting that this experiment is called the
``Wu experiment.''

Yang said: ``The research 
works of Ms C. S. Wu were well known 
for their precision and accuracy. But her 
great success was down to another more 
fundamental reason: in 1956 people did 
not want to do experiments to test parity 
conservation. Why was she willing to do 
such a difficult experiment? Because she 
had the penetrating perception that even 
if parity conservation is not overthrown, 
this fundamental law of nature must be 
tested. Herein resides her greatness.''~\cite{ref58}. 

Lee said: ``I told Chien-Shiung
about the $\theta$--$\tau$ puzzle of the K mesons in high-energy physics,
and also mentioned that the reason might be parity nonconservation. If
parity is not conserved, a result could definitely be obtained in $\beta$
decay. How to test it? We discussed many schemes that day; using
$^{60}$Co was proposed by Chien-Shiung. After I left, she considered it a
`golden opportunity,' and also a challenge to her. Because nobody had ever
done this kind of experiment; although the concept of parity had long been
used in $\beta$ decay and everyone thought parity conservation was of
course right, it had never been tested. So this experiment was very
difficult, a challenge~\ldots Chien-Shiung is a woman with a very strong
sense of career; her personality and determination are also very strong,
and she is extremely persevering; for the cause of science she can
sacrifice her own interests very much''~\cite{ref23}.
After parity nonconservation was discovered, people knew that $\theta$ and
$\tau$ are the same particle, called the K meson. 

The Wu experiment proved
that parity is indeed not conserved in weak interactions, caused a
tremendous shock through the whole physics community, and became one of
the most important experiments of 20th-century physics. James W.~Cronin,
who won the 1980 Nobel Prize for the discovery of charge
conjugation--parity (CP) nonconservation, once said: ``Chien-Shiung Wu's
great discovery opened the golden age of particle physics.'' Of course,
the origin of this experimental discovery was the great, pioneering
theoretical breakthrough of Yang and Lee. 

When I studied at Nanjing
University, I was fortunate to hear Wu give a talk as an alumna, and I
still remember the scene: she used the English word ``ball'' to describe a
sphere; thinking about it now, she was probably talking about the
cobalt-60 nuclei.

\section{Chien-Shiung Wu: a great experimental physicist}

We can summarize some of Wu's characteristics: intelligent, calm,
diligent, hardworking, focused, not fearing difficulties, devoted to
science. She fulfilled what her father told her in childhood: ``Do not
fear difficulties; keep your head down, work hard, and keep moving
forward''~\cite{ref1}. 

As Yang said, ``The research 
works of Ms C. S. Wu were well known 
for their precision and accuracy.'' This has an element of the strengths of Chinese
women, and even more it is an embodiment of the scientific spirit. I hope
this point can encourage more women, in particular Chinese women, to
devote themselves to science. 

Her research fields and achievements were
closely related to her many years of accumulation and expertise. She
valued the development of experimental techniques and instruments, valued
physical meaning, mastered important theories, and used experiments to
verify theory. From her student days she always worked in the related
fields, in particular $\beta$ decay. 

Her experimental work had major
theoretical significance, such as verifying Fermi's theory of $\beta$
decay, the quantum electrodynamic prediction for photon coincidence,
parity nonconservation, the conserved vector current, and double $\beta$
decay---showing that she always kept track of the frontier theories of the
time. 

Whether to falsify or to confirm an important theory, she would go
ahead and do it, believing that even if something seems obviously true by
common sense, if experimental evidence is lacking, it is worth doing. 

I 
think the most valuable point is this: she placed scientific rigor above
competition and honor. This fully displays her scientific spirit. She was
competitive, but even when priority and credit were in danger, she still
insisted on regulating herself by scientific rigor. When priority and
credit were in crisis, and others had already obtained very clear
experimental results, she still insisted on carefully verifying her own
results. This is extremely precious.  In fact, although the Wu experiment on parity nonconservation was
respected in its publication, its originality was indeed damaged. This is
also one of the important factors in her losing the Nobel Prize. If the
Garwin--Lederman--Weinrich experiment had not existed, she would very
likely have shared the Nobel Prize, and the various reasons for her not
receiving it would have been hard to operate. In 1978, Wu became the first
recipient of the Wolf Prize.

The passage of Yang's assessment of Wu quoted above was written by Mr.~Yang
in April 1997 for Wu's 85th birthday. Later, Yang also wrote: ``I once
said that for scientific research to succeed, there are three necessary
conditions: perception,  persistence, and power. Chien-Shiung Wu possessed all
three. Her parity nonconservation experiment encountered extremely many
difficulties; Chapter 9 of \emph{The Biography of Chien-Shiung Wu}
vividly describes how she persisted and how she used power  to overcome
all kinds of difficulties. And the most important was her vision perception: at the
time, many other first-class physicists believed that such a difficult
experiment, once done, would only prove once again that parity is indeed
conserved, and was not worth doing. But she had `unique insight', 
believing that since whether parity is conserved or not in weak
interactions had never been studied before, then whatever the result, this
was an experiment worth doing. This is where her perception  surpassed
others''~\cite{ref59}. 

Lee said: ``She was one of the most outstanding
physicists of the 20th century, and  she achieved great accomplishments in
experimental physics research and played an extremely important role in
advancing the development of contemporary physics''~\cite{ref23}. 

Lee also
said: ``Einstein once wrote: `At a time when a towering personality like
Mme Curie has come to the end of her life, let us not merely rest content
with recalling what she has given to mankind in the fruits of her work. It
is the moral qualities of its leading personalities that are perhaps of
even greater significance for a generation and for the course of history
than purely intellectual accomplishments~\ldots Her strength, her purity
of will, her austerity towards herself, her objectivity, her incorruptible
judgment---all these were of a kind seldom found joined in a single
individual~\ldots Once she had recognized a certain way as the right one,
she pursued it without compromise and with extreme tenacity.' I think that,
in remembering Chien-Shiung Wu, applying Einstein's words of praise for
Marie Curie to her could not be more appropriate''~\cite{ref23}.

In 1958, Lee, Yang and Wu simultaneously received honorary doctoral degrees
from Princeton University. 

Wu's scientific life was set against
the background of 20th-century Chinese and world history. Wu's teacher
Segr\`e said (quoted in a speech of Yang): ``This trio of Chinese physicists shows what China’s future contribution to physics could be if that great country overcomes the period of revolutionary convulsions and resumes its historic role as one of the leaders of civilization, as witnessed by the early European travelers, to their astonishment.''~\cite{ref60}.

\end{document}